\documentclass[twocolumn]{aastex701}

\newcommand{\project}[1]{\emph{#1}}
\newcommand{\Gaia}{\project{Gaia}}

\begin{document}

\title{Starspots reveal spin-orbit alignment in binaries}

\author[orcid=0000-0002-6650-3829,sname='Sagynbayeva']{Sabina Sagynbayeva}
\altaffiliation{CITA National Fellow}
\affiliation{McGill University, Trottier Space Institute, 3550 rue University, Montreal, QC, H3A 2A7, CAN}
\email[show]{sabina.sagynbayeva@mcgill.ca}  

\author[orcid=0000-0003-0174-0564,sname='Casey']{Andrew R. Casey}
\affiliation{Center for Computational Astrophysics, Flatiron Institute, 162 Fifth Avenue, New York, NY 10010, USA}
\affiliation{School of Physics and Astronomy, Monash University, VIC 3800, Australia}
\email{acasey@flatironinstitute.org}

\begin{abstract}
The formation and subsequent evolution of a binary system is encoded in part by stellar obliquity: the angle between a star's spin and its companion's orbit.
Tides can only realign the closest pairs, which suggests that pairs formed from one rotating disk should be aligned, and pairs with moderate separations that form in a turbulent cloud may not be aligned.
Measuring stellar obliquities usually requires spectroscopy or asteroseismology of each star, which limits samples to $\sim$$10^3$ binaries, most of which are hotter than the Sun.
Whether the spins of cool stars in binaries are aligned with their orbits has not been tested in large samples.
Here we show that cool main-sequence stars in face-on orbits are less often detected as spotted rotational variables, and they vary less, than stars in edge-on orbits.
Among $\sim\!10^6$ binaries in \Gaia\ DR4, we find that stars in face-on orbits are 14\% less often detected as spotted variables, and 10\% quieter when they are, than stars of the same color, magnitude, parallax and orbit significance in edge-on orbits. This is expected if spins are aligned with orbits: a star in a face-on orbit is then seen near its pole, where spots barely modulate its light.
We confirm this result is more significant for systems with well-characterised orbits, and it expectantly disappears when inclinations are shuffled among matched stars.
\Gaia\ DR4 enables population-level inference of spin--orbit alignment in cool stars using only photometry.
\end{abstract}


\section{Introduction} 
% \todo{Update figures to make wording more specific RE twins-> peers, etc? change Fig 2 'the host' to Gaia DR4 xxxx}
Most stars form in multiple systems. Stellar obliquity refers to the angle between a star's rotation axis and the orbit of its companion, and it can encode a record of how that system formed \citep{2023ASPC..534..275O}. A companion formed by disk fragmentation around a primary star will share the angular momentum of the disk, such that the spins of both stars and their orbital plane are expected to be close to parallel \citep{2023ASPC..534..275O,2018MNRAS.475.5618B}. In contrast, stellar pairs that form by turbulent fragmentation of a core get spins with random orientations, and those spins remain partially misaligned even after the pairs migrate to smaller separations \citep{2016ApJ...827L..11O}. 

Encounters and chaotic accretion can tilt the disk away from the stellar spin, even for a single star \citep{2010MNRAS.401.1505B}. 
Tidal torques scale with orbital separation as $\Gamma \propto a^{-6}$, so tides can only bring spins back to alignment for very close binaries. For this reason,  binaries with periods of hundreds of days have likely retained their primordial orientation. The same logic scales to planetary systems, where the obliquities of host stars can be used to test models of planet formation and migration. Indeed, stellar obliquities have been crucial to our understanding that we cannot assume that a star and its disk are initially aligned \citep{2022PASP..134h2001A}.

Measurements of spin--orbit obliquities in binaries are relatively rare, and most come from close-in systems.
In eclipsing binaries, the Rossiter--McLaughlin effect and apsidal motion provide a direct obliquity measurement. The \project{BANANA} project found that both stars of DI Herculis have spins almost perpendicular to the orbit \citep{2009Natur.461..373A}, but 48 of 51 close double stars are consistent with being aligned \citep{2022ApJ...933..227M}. These systems have periods between days to tens of days, where tides might have erased the primordial orientation. For wider pairs, \citet{1994AJ....107..306H} compared stellar inclinations from $v \sin i$, rotation periods, and radii with the inclinations of visual orbits, and found that binaries with separations $\lesssim$30\,au are aligned.

Larger samples became possible with astrometric orbits in \Gaia\ DR3 \citep{2023A&A...674A...1G}. Among 2,727 binaries with F-type primaries and periods of 50--1000 days, stars in face-on orbits have smaller line broadening than stars in edge-on orbits; the spins are aligned in circular orbits and often misaligned in very eccentric orbits \citep{2024ApJ...975..149M}. A similar comparison of 917 binaries with B8--F1 primaries yields an aligned fraction of 75\% \citep{2024ApJ...975..153S}. Asteroseismic inclinations combined with \Gaia\ orbits add a few more systems \citep{2023MNRAS.521L...1B}. Unfortunately, all of these methods require high-resolution spectra or long observing campaigns to gather precise light curves, thereby limiting samples to thousands at most.

The inclination of a stellar spin can be measured in three ways.
The first is to combine $v \sin i$ with the rotation period and the radius \citep{2020AJ....159...81M}. The second uses the relative heights of the rotationally split modes of stellar oscillations. The last is a population-level approach, where the photometric amplitude of spot modulation is used to infer spin inclination: a pole-on star shows little photometric variability because spots are not rotating in and out of view \citep{2020A&A...636A..43N}. \citet{2015ApJ...801....3M} found that cool Kepler planet hosts have larger modulation amplitudes than other Kepler stars, as expected if their spins are aligned with the transiting orbits. 

\Gaia\ now makes this photometric test possible for binaries. The non-single-star catalogue of \Gaia\ DR3 gave the first large sample of astrometric orbits, with orbital inclinations, for unresolved binaries \citep{2023A&A...674A..34G,2023A&A...674A...9H}, and Gaia DR4 gives more than 3.6 million orbital solutions \citep{Arenou2026}. The same epoch photometry gives rotation periods and spot-modulation amplitudes, for 17 million stars in DR4 \citep{Distefano2026}. For tens of thousands of stars, \Gaia\ thus measures both the inclination of the orbit and the spot modulation of the star, without spectroscopy. In this Letter we use the astrometric orbits and the rotational modulation catalogue of \Gaia\ DR4 to test whether stellar spins are aligned with the orbits of their companions. 

%If spins and orbits are aligned, stars in face-on orbits are seen near pole-on, so they should be found as rotational variables less often, and with smaller amplitudes, than stars in edge-on orbits. If spins are random, the orbital inclination should have no effect. We compare each host with peers matched in color, magnitude, parallax and orbit significance, and we find the signature of alignment.

\section{Data} \label{sec:data}
\subsection{The sample}
We used three \Gaia\ DR4 tables from the ESA archive: \texttt{nss\_two\_body\_orbit}, \texttt{vari\_rotation\_modulation}, and \texttt{gaia\_source}, with the solution types \texttt{Orbital} and \texttt{AstroSpectroSB1} \citep{Gaia2016,Gaia2026,Arenou2026,Distefano2026}. We restricted to systems where the detected significance of the orbital semi-major axis exceeds 10, and $G<15$, $G_{\rm BP} - G_{\rm RP} \geq 0.6$. 
%The catalogue gives the \texttt{Orbital} solution type to the orbits of significance above 5 [CITE]. 
These cuts yielded 1,506,838 sources with orbits.

{We kept the sources inside the region of the color--magnitude diagram in which the DR4 rotation pipeline searched for modulation \citep{Distefano2026}, with the absolute magnitude computed from $G$ and the parallax of the orbit solution. A source outside this region can never be found as variable in our experiment. This left 972,901 sources. We also require the orbital inclination to have an uncertainty below $10^\circ$.}
% We constructed a sample of cool main-sequence stars with measured rotation periods in \Gaia\ DR4 by defining a selection in photometry and absolute magnitude, where we require the orbital inclination to have an uncertainty less than $10^\circ$.
\citet{Distefano2026} sorted 17 million rotation periods of the \texttt{vari\_rotation\_modulation} into three samples by how often the same period was detected. The most reliable sample is the one where the period was found again, within 20\%, in at least two {140-day} separate segments {of the light curve}. The sample is selected with the rule of the classification script\footnote{\url{https://github.com/elisadistefa/A-galactic-census-of-stellar-magnetic-activity},
\texttt{scripts/classify\_quality\_samples.py}.}, from the columns
\texttt{num\_valid\_segments} and \texttt{best\_rotation\_period} and the
period of the whole light curve, which is the last entry of
\texttt{segments\_rotation\_period}.
We require a rotation period between 1 and 25 days and a mean amplitude below 0.1 mag. The amplitude $A$ is the column \texttt{mean\_fit\_amplitude}, which is the peak-to-peak amplitude of a sine wave fit to the $G$-band light curve, averaged over segments. {Below 25 days, every 140-day segment covers more than five rotations.}
% I think the above todo is wrong and we should remove it from here and just put it in discussion. i can write about that.
The lower limit on the period and the limit on the amplitude remove the fastest and the largest signals, which are more likely than others to come from eclipsing or distorted close pairs and not from spots. The final sample consists of 928,433 sources.

We use two terms for these stars throughout:
\begin{itemize}
    \item \textbf{Host}: a \Gaia\ DR4 source with an astrometric orbit that passes all the cuts above. \Gaia\ does not individually resolve the pair, so the photocenter of the host moves with the orbit and the measured photometry is a luminosity-weighted combination of the pair. We call the other star in the orbit the \emph{companion}. There are 928,433 hosts.
    \item \textbf{Variable host}: a host that is in the most reliable sample of \texttt{vari\_rotation\_modulation}, with a rotation period between 1 and 25 days and a mean amplitude $A$ below 0.1 mag. There are 34,946 variable hosts.
\end{itemize}

\begin{figure*}[ht]
    \center
    \includegraphics[width=0.9\textwidth]{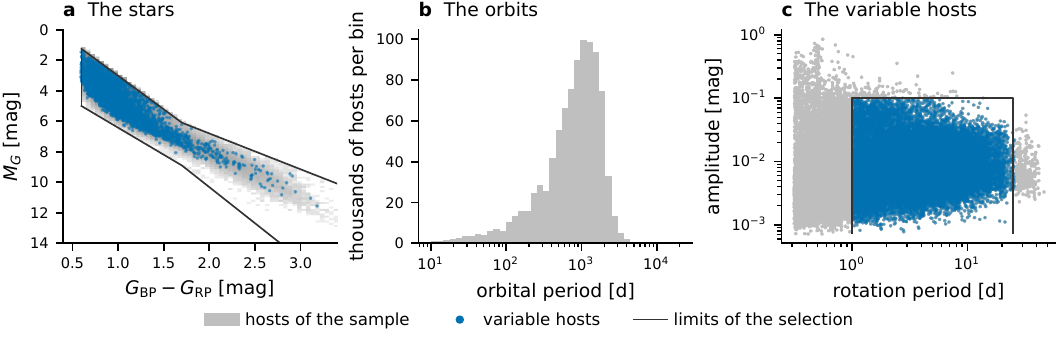}
        % CHECK: is blue the 34,946 variable hosts? And what are the 51,834 in panel (c)? This number is not explained in the text (the reliable sample before the period and amplitude cuts?).
        \caption{The 928,433 hosts in grey, the variable hosts in blue. (a) The hosts on the color-magnitude diagram; (b) Orbital periods. (c) Rotation period and mean amplitude of the 51,834 hosts.}
        \label{fig:sample}
\end{figure*}

%\todo{this following short paragraph feels awkward here. Needs expanding or moving or removing}
We show the selected sample in Figure \ref{fig:sample}. Panel (a) shows the hosts in a color-magnitude diagram, indicating the selection region. Panel (b) shows their orbital periods, with quartiles of 473, 887, 1393 days; for a total mass of 1.5 $M_\odot$, these correspond to separations of 1.36, 2.07, 2.79 au. Half of the hosts are closer than $\sim$700 pc. Panel (c) shows the variability cuts, which show the variable hosts picked.

\begin{figure*}[ht]
    \center
    \includegraphics[width=0.9\textwidth]{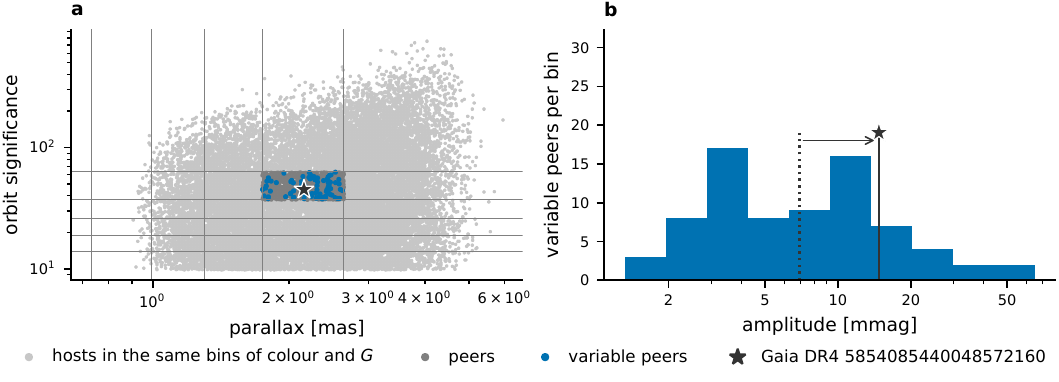}
        \caption{Peers. (a) The hosts in the outlined bin of color and $G$ (light grey), shown in parallax and orbit significance; the lines are the edges of the bins in these two quantities. The peers of the host (star) are the other hosts in its cell (grey, or blue if variable). (b) The two numbers computed for this host. Its contribution to the expected number of variable hosts is the fraction of its peers that are variable. Its relative amplitude compares $\ln A$ of the host (solid line) with the mean $\ln A$ of its variable peers (dotted line); the histogram shows the amplitudes of its variable peers.}
        \label{fig:peers}
\end{figure*}

Whether a host is photometrically variable depends on many things that have nearly nothing to do with its orientation: its color, its brightness, and how many \Gaia\ transits it has. 
%Across the bins of color and $G$ alone, \todo{the fraction of hosts that are variable goes from 2.05\% to 7.1\%.} 
For this reason, we compare each host only with hosts that are similar to it in these respects. We use the following terms:
\begin{itemize}
    \item \textbf{Cell}: we divide the hosts into six bins of equal number in: color; $G$ magnitude; parallax; and orbit significance. A cell is one combination of these bins. Of the $6^4 = 1{,}296$ cells, 1,016 have hosts. 
    \item \textbf{Peers}: the peers of a host are the other hosts in the same cell. The median host has 1,512 peers.
    \item \textbf{Variable peers}: the peers of a host that are also variable hosts.
    \item \textbf{Expected number of variable hosts}, $m$: the number of variable hosts that the set would contain if being variable did not depend on the orbital inclination. Specifically, for any set of hosts, it is the sum over those hosts of the fraction of each host's peers that are variable. 
    \item \textbf{Detection ratio}, $r = n/m$: the number $n$ of variable hosts in a set divided by the expected number $m$. If spins are oriented at random with respect to orbits, $r = 1$ for any set of hosts selected by orbital inclination.
    \item \textbf{Relative amplitude}, $\Delta \ln A$: for a variable host, $\ln A$ minus the mean $\ln A$ of its variable peers. We report means of $\Delta \ln A$ as percentages, {$100(e^{\overline{\Delta\ln A}}-1)$}.
\end{itemize}
{28 hosts have no peer; they are left out of every comparison below, which therefore uses 928,405 hosts, 34,944 of them variable.} Figure \ref{fig:peers}a shows one host, \Gaia\ DR4~5854085440048572160, and its peers. Figure \ref{fig:peers}b shows the fraction of its variable peers, which is its contribution to $m$, and its relative amplitude.

%

% \subsection{Uncertainties}
% \todo{this paragraph needs work but i am le tired, and i dont think it needs to be a subsection}
We compute the host's expected probability of being variable as the fraction of its peers that are variable. For face-on hosts and edge-on hosts separately, we divide the observed number of variable hosts by the sum of those expected chances. Then, we divide the face-on value by the edge-on value, which in the ``baseline" analysis (or the fiducial analysis) is 0.863. This means that face-on hosts are found variable 14\% less often. We then compare all the variable stars by computing the log of the amplitude ratio between one variable star and its variable peers, which says how much quieter or louder that star is. Averaging that log over face-on stars and over edge-on stars gives the value of 0.895 for the baseline analysis, which means that a typical face-on variable star is 10\% quieter than a typical edge-on variable star. 

Every ratio in this Letter is an observed count $n$ divided by an expected count $m$. We treat $n$ as a Poisson count with mean $rm$ and use a prior proportional to $r^{-1/2}$ on the ratio $r$, so its posterior is a gamma distribution with shape $n + 1/2$ and rate $m$. For a ratio of two ratios, such as face-on over edge-on, we quote the same percentiles of the ratio of 4,000 draws from the two posteriors. For the amplitudes, we report the mean relative amplitude and its standard error, as a percentage.

\section{Results} \label{sec:results}
\begin{figure*}[ht]
    \center
    \includegraphics[width=0.9\textwidth]{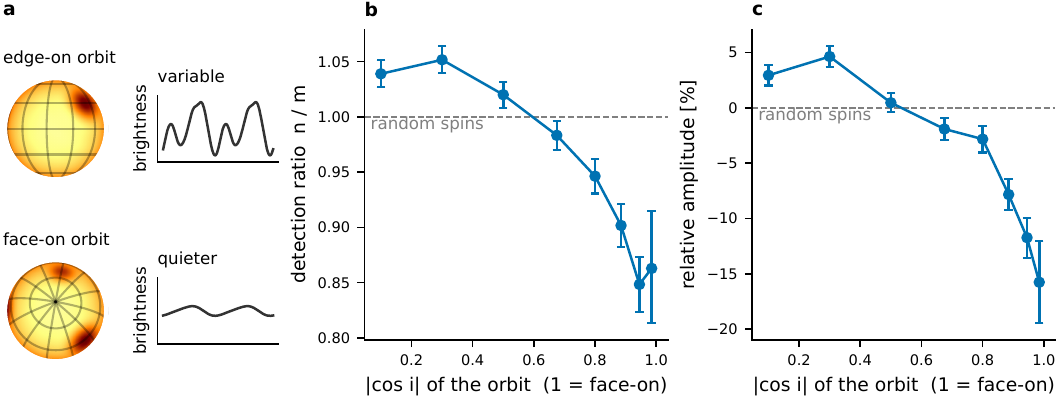}
        \caption{(a) One spotted star, drawn with \texttt{jaxoplanet.starry}, seen from the side and from $10^\circ$ off the pole, with its brightness over two rotations. If spins follow orbits, the first is the view of a star in an edge-on orbit and the second the view of a star in a face-on orbit. In this drawing the brightness changes by 3.6\% and by 0.7\%. (b) Detection ratio: the number of variable hosts divided by the expected number, against $\cos i$ of the orbit. Points are posterior medians with 1 $\sigma$ error bars. (c) Mean relative amplitude of the variable hosts, against $\cos i$ of the orbit. Points are posterior means with standard errors.}
        \label{fig:claim}
\end{figure*}

In Figure \ref{fig:claim}b, we show the detection ratio in bins of $|\cos i|$ of the orbit. Random spins predict a flat line at 1. The detection ratio falls towards the face-on orbits {(1.04 for $|\cos i|<0.2$ and 0.86 for $|\cos i|>0.97$}). Note that the ratio is computed relative to an expected number for that cell, such that ratios exceeding 1 are allowed. In the subsamples that we looked at, the ratio is 1.03--1.08 in the most edge-on bins and 0.75--0.90 in the most face-on bins. In Figure \ref{fig:claim}c, we show the mean relative amplitude of the variable hosts in the same bins. Random spins again predict a flat line at zero. The mean relative amplitude is +2.9\% in the most edge-on bin and -15.8\% in the most face-on bin. Variable hosts in edge-on orbits have amplitudes 3--5\% larger than their variable peers, and those in face-on orbits 15--25\% smaller.

\begin{figure}[ht]
    \center
    \includegraphics[width=0.46\textwidth]{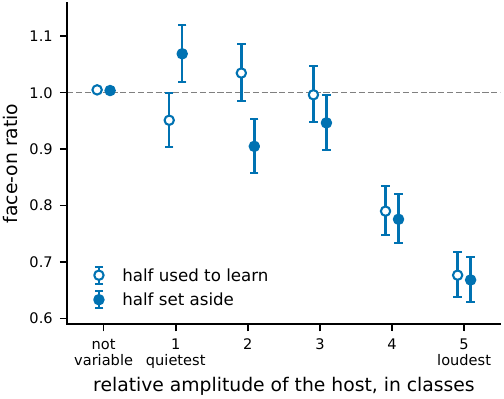}
        % CHECK: (1) this caption assumes nothing is tuned on the "half used to learn"; if something is (class boundaries?), say what. (2) Are the points posterior medians with 1 sigma error bars, as in Fig. 3b?
        \caption{Face-on ratio (the number of hosts with $|\cos i| \geq 0.85$ divided by the number expected from their peers) for hosts that are not variable, and for variable hosts in five classes of relative amplitude, from the quietest (1) to the loudest (5). The hosts are split at random into two halves (open and filled circles). Points are posterior medians with $1\sigma$ error bars. If spins were random with respect to orbits, all points would lie at 1.}
        \label{fig:pred}
\end{figure}

We also ask whether the relative amplitude of a host predicts the inclination of its orbit. For this, we define the \textit{face-on ratio} of a set of hosts: the number of hosts in the set with face-on orbits ($|\cos{i}|\geq 0.85$), divided by the sum over those hosts of the fraction of each host's peers that have face-on orbits. Like the detection ratio, it is 1 if spins are random. We split our sample at random into two halves. 
We then divide the variable hosts in each half into five classes based on their relative amplitudes, from class 1 (the quietest) to class 5 (the loudest). Using only the first half of the sample, we determine the amplitude boundaries of these five classes and calculate the fraction of face-on orbits in each class. The second half is not used in this step. Figure \ref{fig:pred} shows the face-on ratio in each class for both halves. In the held-out half, this ratio is close to unity for non-variable hosts (1.01) and the three quietest classes (1.00, 0.98, and 1.03), but falls below unity for classes 4 and 5. We then estimate the probability of a face-on orbit for each host in the second half by using only the face-on fraction among its peers and correcting this estimate by the face-on ratio of its amplitude class, as measured in the first half. For hosts in the loudest class, this correction reduces the predicted probability of a face-on orbit from 11.8\% to 7.9\%. We expect the strongest deviation from unity to appear only in the loudest class, since a large amplitude requires a more edge-on viewing geometry.
%

\begin{figure*}[ht]
    \center
    \includegraphics[width=0.9\textwidth]{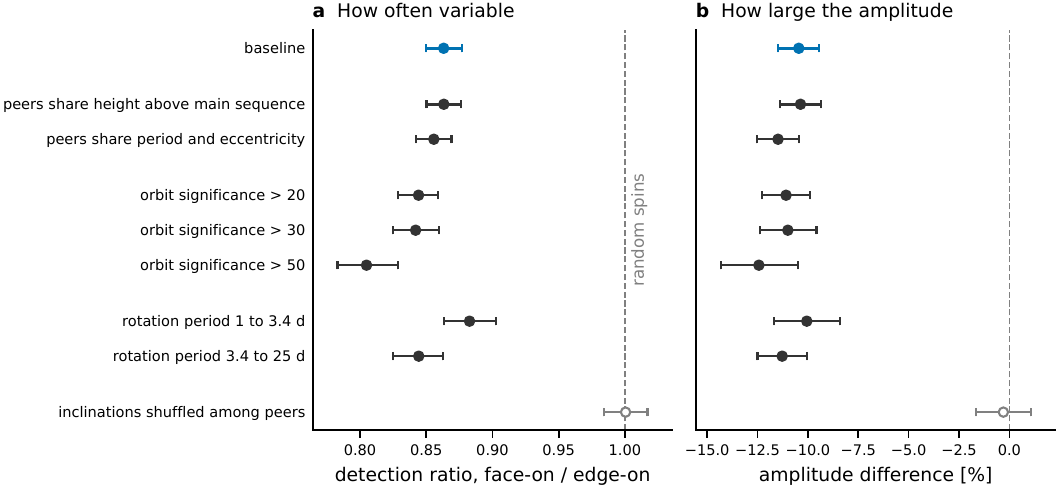}
        \caption{The two summary numbers, measured in many other ways. (a) Face-on/edge-on detection ratio: the detection ratio of hosts in face-on orbits ($|\cos i| > 0.8$) divided by that of hosts in edge-on orbits ($|\cos i| < 0.5$). We report the median and standard deviation. (b) Amplitude difference between variable hosts in face-on and in edge-on orbits; means with standard errors. The first row (blue) is the baseline. The next two define the cells differently, the next three keep only better-measured orbits, and the next two split the variable hosts at the median rotation period, 3.4 days. The last row (open, grey) is the mean and standard deviation of 20 shuffles of the inclinations among peers. Random spins give the dashed lines.}
        \label{fig:tests}
\end{figure*}

% \subsection{Test of Caveats}
% \todo{I dont think we need this as a subsection header: it could just be integrated as regular text in the results section}
A trend like that in Figure \ref{fig:claim} could have other different causes. We repeat the analysis for other numbers of explanations. For each test, we compute two summary numbers:
% CHECK: these cuts are written as cos i, not |cos i|. Gaia inclinations run from 0 to 180 deg, so was the absolute value used?
\begin{itemize}
    \item \textbf{Face-on/edge-on detection ratio}: the detection ratio of hosts in face-on orbits ($|\cos i| > 0.8$) divided by the detection ratio of hosts in edge-on orbits ($|\cos i| < 0.5$).
    \item \textbf{Amplitude difference}: the mean relative amplitude of variable hosts in face-on orbits minus that of variable hosts in edge-on orbits, with the same cuts on $\cos i$.
\end{itemize}
For the baseline analysis, these are 0.863 (0.849--0.876) and $-10.5\%$ ($-11.5$ to $-9.4\%$). Thus, relative to their peers, variable hosts are 14\% rarer in face-on orbits than in edge-on orbits, and 10\% quieter. All the test results are shown in Figure \ref{fig:tests}.

\citet{Arenou2026} report that DR4 has too few edge-on orbits and,
to a smaller extent, too few face-on orbits. In our sample, 11.2\% of hosts have $|\cos i|>0.85$ and 20.1\% have $|\cos i|<0.2$. However, we do not count the orbits, and instead we ask ``among the orbits at a given inclination, how many of the hosts are variable, compared with the number expected from their peers?" Therefore, the number of orbits in each inclination bin cancels out, but incorrect inclination measurements can still affect the result, blurring the trend. 
% \sabinasays{If face-on orbits were more common in cells where variable hosts are rare, face-on hosts would include fewer variable hosts without any link between spins and orbits. Comparing each host with its peers should remove this, and we check that it does.} 
If face-on orbits were more common in cells where variable hosts are intrinsically rarer, we would expect to find fewer variable hosts among face-on systems simply because of how hosts are distributed across cells, even if stellar spins and orbital orientations were unrelated. By comparing each host with its peers, we already remove this effect, and we verify that any remaining difference cannot be explained simply by the distribution of hosts across cells.
Furthermore, even though comparing each host with its peers should account for that, we still check that wrong inclinations do not corrupt the trend. We created shuffled catalogues in which spins and orbital inclinations are independent, and analyzed them using exactly the same procedure as the original catalogue. For each cell, we collect the orbital inclinations of all its hosts and randomly redistribute them among the hosts in that same cell. We repeat this process for every cell and calculate the same two summary numbers as before. This would show whether the observed trend could arise simply from differences in the inclination distributions between cells or from the counting procedure itself. As expected, the shuffled catalogues show no trend, with a mean face-on/edge-on detection ratio of $1.003 \pm 0.017$ and the mean amplitude difference of $+0.1 \pm 1.1\%$ (mean and standard deviation of 20 shuffles). This suggests that the observed trend is not caused by differences in the inclination distributions between cells.

At the same time, if the orbits of variable hosts were measured less accurately than those of other hosts, more of them could be shifted out of the face-on inclination bins. This would result in an apparent shortage of variable hosts in face-on orbits. However, this might not be a major effect, since peers are already matched in orbit significance. To test whether orbital measurement quality affects the result, we recompute the two summary numbers using increasingly significant orbits (orbit significance above 20, 30, and 50). If the observed trend were caused by poorly measured orbits, it should become weaker when these systems are removed. On the other hand, if the incorrect inclinations dilute the trend by mixing face-on and edge-on systems, selecting better-measured orbits should make the trend stronger. The face-on/edge-on detection ratio goes from 0.863 for all orbits to 0.845, 0.842 and 0.806, and the amplitude difference from $-10.5\%$ to $-11.1\%$, $-11.0\%$ and $-12.4\%$. Thus, the trend persists and becomes stronger when restricting the sample to better-measured orbits. Though this is consistent with the idea that incorrect inclinations dilute the observed trend, these cuts alone cannot show the definitive proof of that because they also change the composition of the binary sample. 

There could also be properties in which a host and its peers are not matched, but which correlate with orbital inclination and affect the probability of detecting stellar variability. For example, a host star  may have a bright companion, be younger, or have evolved away from the main sequence. Therefore, if face-on orbits were more common around stars with brighter companions, this could lead to fewer detected variables among them. To test this bias, we add the position relative to the main sequence to the quantities that define the cells, so that peers also match in it. This gives a face-on/edge-on detection ratio of 0.863 and an amplitude difference of $-10.4$\%. 

The same bias can happen for close companions, because close companions can affect stellar rotation through tidal interactions. Additionally, the quality of an orbital fit can depend on the orbital period and eccentricity, with different behavior for short- and long-period orbits and for circular and eccentric systems. To account for orbital effects, we define the cells with orbital period and eccentricity in place of parallax, so that peers also match in these. The resulting face-on/edge-on detection ratio is 0.856, with an amplitude difference of $-11.5$\%. 

Finally, some of the host systems may actually be triples, consisting of a close binary that \Gaia\ cannot resolve, and a third star orbiting the pair. Eclipses or tidal distortions in the inner binary can produce periodic brightness variations on timescales of a few days, which may be mistaken for stellar rotation and included in the rotation catalogue \citep{Distefano2026}. If the inner binary is aligned with the outer orbit, these systems would therefore be more likely to appear variable when the outer orbit is also edge-on. This could produce an apparent alignment between variability and orbital inclination. Instead, the alignment would be between the inner and outer orbits. These unresolved close binaries are expected to have short orbital periods. Therefore, we divide the variable hosts into two groups at the median rotation period of 3.4 days. If unresolved close binaries were responsible for the observed trend we would expect it to be concentrated in the fast-rotating group. However, the trend is at least as strong among variable hosts with longer rotation periods.

\section{Discussion} \label{sec:discussion}
\subsection{Comparison with earlier work}
The same idea as in this work was first used for planet hosts, whose transiting orbits are all edge-on, which showed that cool Kepler planet hosts have greater variations than other Kepler stars \citep{2015ApJ...801....3M}. \citet{masuda2026kepler} showed that such comparisons can be confounded, for example, by different apparent magnitudes in the two samples, but they still find larger amplitudes for hosts cooler than about 6,100~K after matching in magnitude, radius, and rotation period. This is the same role played by the choice of the peers in this work. 

\begin{figure*}[ht]
    \center
    \includegraphics[width=0.9\textwidth]{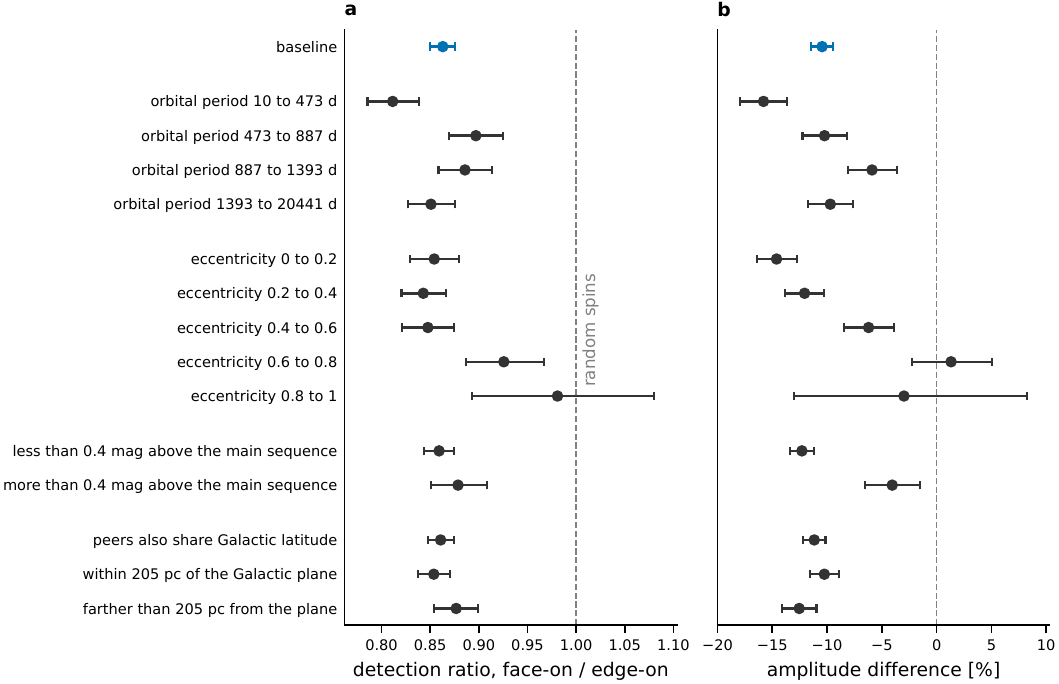}
        \caption{The two summary numbers of Figure~\ref{fig:tests}, for the four quartiles of orbital period; five ranges of eccentricity; hosts less and more than 0.4\,mag above the main sequence for their color; and peers that also share Galactic latitude, and hosts nearer and farther than the median distance from the Galactic plane, 205\,pc. Within each subset, cells and peers are made from the hosts of the subset alone. The first row (blue) is the baseline.}
        \label{fig:moretests}
\end{figure*}

Moreover, our result agrees with two other works with \Gaia\ DR3 astrometric binaries, which used the line broadening of the primaries. \citet{2024ApJ...975..149M} studied 2,727 F-type primaries with periods of 50-1000 days and found a mean spin-orbit angle of $6.9^{+5.4}_{-4.1}$ degrees for orbits with $e<0.15$, rising to $46^{+26}_{-24}$ degrees for $e>0.7$. \citet{2024ApJ...975..153S} found that $75\pm5\%$ of 917 primaries of types B8-F1, with periods of 100-3000 days, are aligned, and that orbits with $e>0.4$ do not show alignment. Both samples are hotter than the Sun, because line broadening needs a spectrum and a fast rotator. Our hosts are redder than $G_{\rm BP}-G_{\rm RP}=0.6$, i.e., late-F, G, K, and M dwarfs, which rotate slowly but have spots. Our result therefore extends the evidence for spin-orbit alignment in binaries of a few au to cool stars. The two works also show that there is less alignment in eccentric orbits, and \citet{2026arXiv261133506B} found that misalignment grows with eccentricity also for stars with cold giant planets and brown dwarfs. In Figure \ref{fig:moretests}, we repeat our test in five ranges of eccentricity, from circular orbits to $e>0.8$: the face-on/edge-on detection ratios are 0.85, 0.84, 0.85, 0.93 and 0.98, and the amplitude differences are $-15$, $-12$, $-6$, $+1$ and $-3\%$. As in hotter stars, the deficit weakens in eccentric orbits. The detection ratio stays near 0.85 up to $e=0.6$ and is 0.93 between 0.6 and 0.8, and the amplitude difference shrinks from $-15\%$ in round orbits to about zero between $e=0.6$ and 0.8. To claim the definitive eccentricity cut-off for aligned orbits requires careful modeling, which is out of scope for this paper, but will be done in future work.

\subsection{Stellar inclinations from spot modulation}
Spot modulation depends on the stellar inclination only through $\sin i_\star$, which means the spin and its reverse look the same. In this work we use $|\cos i|$. Therefore, by ``aligned" we mean both aligned and anti-aligned configurations. However, our result is a statement about the population rather than statements about individual systems. It says that spins lie closer to the orbit axes than random orientations would put them. 

\Gaia\ records the luminosity-weighted sum of both stars in a binary system, so the modulation can come from either star. The photocenter follows an orbit with a semi-major axis $a_0=a(B-\beta)$, where $B$ is the companion's fraction of the total mass and $\beta$ is its fraction of the total light. As a result, binaries with components of equal mass and brightness have zero photocenter changes due to binarity, and are less likely to enter our sample. Most systems in the sample are therefore likely dominated by one star in terms of their light, and this star is also the most likely source of the detected variability. It also implies that our sample would be biased away from near-equal mass systems.

Light from the companion would dilute the observed variability amplitude regardless of orbital inclination. However, this can produce an inclination-dependent trend only if the companion's contribution to the total light also varies with inclination. An unresolved binary can appear brighter than a single star of the same color, and therefore sits above the single-star main sequence in a color–magnitude diagram. We see in Section \ref{sec:results} that peers that also share the height above the main sequence, which also tracks the companion's light, give the same result as the baseline. If both stars are aligned with the orbit, which of them carries the spots does not matter. Dilution should, however, weaken the trend where the companion is bright. We check that in Figure \ref{fig:moretests} and see that the detection ratios agree for hosts less than 0.4 mag above the main sequence for their color and hosts more than 0.4 mag above. 

Finally, how strongly the amplitude depends on inclination depends on where the spots are. Spots at low and intermediate latitudes, like those of the star in Figure~\ref{fig:claim}a, would modulate the light much less when seen from near the pole. In contrast, polar spots produce little modulation regardless of viewing angle, and some spot distributions can even produce a non-monotonic dependence of amplitude on $i_\star$ \citep{2020A&A...636A..43N}. Thus, if spins are aligned, the size of the trend measures how much of the modulation of cool stars comes from spots at low latitudes.

% \subsection{Could \Gaia create the trend?}

\subsection{Primordial vs. tidal alignment}
Tidal interactions can align stellar spins with the orbital angular momentum, but the timescale increases steeply with orbital separation. For stars with convective envelopes, the synchronization timescale scales approximately as $(a/R)^6$, or as $P^4$ at fixed stellar masses and radii \citep{1977A&A....57..383Z,1981A&A....99..126H}. This makes tidal effects rapidly less important as the orbital period increases. In solar-type binaries, the circularization cutoff reaches only about 15 days even in the 7 Gyr-old open cluster NGC 188 \citep{2004ApJ...602L.121M}. Our sample starts at 10 days, the shortest period searched in \Gaia\ DR4 \citep{Gaia2026}, and has a median orbital period of 887 days. At 100, 300, and 1000 days, the tidal timescale would be $\sim{}10^4$, $\sim{}10^6$, and $\sim{}10^8$ times longer than at 10 days, so even if tidal alignment acts faster than circularization, it could not have aligned most of our sample. This suggests that much of the alignment may be primordial. To see this, in Figure \ref{fig:moretests}, we split by orbital period. It shows that the trend does not fade with period, as primordial alignment predicts. It, however, is strongest in the shortest quartile, which still reaches 473 days.

\subsection{How strong is the alignment, and for which binaries?} 
The 14\% deficit of variable hosts in face-on orbits is not the fraction of aligned spins, and it is smaller than full alignment would give. Our face-on bin, defined by $|\cos i|>0.8$, includes orbits with inclinations as large as $37^\circ$, where starspots can still rotate in and out of view. Secondly, the rotation catalogue has a detection threshold, so the face-on hosts that are detected as variable are preferentially those with the strongest modulation. This selection bias can reduce the amplitude difference among the detected variables. Turning it into a fraction of aligned spins would require additional modeling, which we leave to our future work. 

Our result applies to the binaries that \Gaia\ resolves as astrometric orbits: periods from 10 days to a few years, most of them shorter than the 5.5 years of DR4, separations with quartiles of 1.4, 2.1 and 2.8 au. All of them lie far inside the separation of 30-40 au below which spins of visual binaries are found to be aligned \citep{1994AJ....107..306H,2026ApJ..1002L..36P}, so our sample cannot locate that transition. Instead, it shows that, within a few au, the spins of cool stars are aligned with the orbits of their companions.

\section{Conclusions}\label{sec:conclusions}
We tested whether the spins of cool stars in binaries follow the orbits of their companions, using only \Gaia\ DR4, using the orbital inclinations of 928,405 astrometric binaries and the rotational modulation of the 34,944 of them that are spotted variables. Each host was compared only with its peers: hosts of the same color, magnitude, parallax, and orbit significance. 
We find:
\begin{enumerate}
    \item Hosts in face-on orbits are detected as spotted variables 14\% less often than hosts in edge-on orbits, and 10\% quieter when they are (Figures~\ref{fig:claim} and \ref{fig:tests}). Randomly-oriented spins would show no difference.
    \item The variational amplitude of a host can predict the orientation of its orbit, when conditioned on peer samples.
    % \item The trend does not seem to fade with orbital period, indicative that the alignment is likely primordial.
%    \item A forward model would turn the deficit into a fraction of aligned spins.
    \item Within a few au, the spins of cool stars are aligned with the orbits of their companions.
\end{enumerate}

\begin{acknowledgments}
    This work has made use of data from the European Space Agency (ESA) mission {\it Gaia} (\url{https://www.cosmos.esa.int/gaia}), processed by the {\it Gaia} Data Processing and Analysis Consortium (DPAC, \url{https://www.cosmos.esa.int/web/gaia/dpac/consortium}). Funding for the DPAC has been provided by national institutions, in particular the institutions participating in the {\it Gaia} Multilateral Agreement.

    This project was developed in part at the 2026 Gaia Relay in New York City, hosted by the Center for Computational Astrophysics of the Flatiron Institute.

    This work used computing resources and data services provided by the Flatiron Institute, including the Gaia DR4 mirror and computing infrastructure supported by the Scientific Computing Core at the Flatiron Institute, a division of the Simons Foundation.

    This research has made use of SciX, a scientific literature search and discovery platform, funded by NASA under Cooperative Agreement 80NSSC21M0056.

    \textit{LLM disclosure}: S.S. used Claude Sonnet 5.5 for figure adjustments, help with \texttt{astroquery}, finding references for software, and for troubleshooting different explanations of the trend.
\end{acknowledgments}

\begin{contribution}
    S.~S. developed the idea, the initial analysis, and performed the initial write-up. 
    A.~R.~C. helped with the idea development and the write-up.
\end{contribution}
\facilities{Gaia}

\software{
    astropy \citep{2013A&A...558A..33A,2018AJ....156..123A,2022ApJ...935..167A},
    astroquery \citep{2019AJ....157...98G},
    astropy-healpix, with HEALPix \citep{2005ApJ...622..759G},
    JAX \citep{jax2018github},
    jaxoplanet \citep{jaxoplanet}, with the starry algorithm \citep{2019AJ....157...64L},
    matplotlib \citep{2007CSE.....9...90H},
    numpy \citep{2020Natur.585..357H},
    pandas \citep{mckinney-proc-scipy-2010,reback2020pandas},
    scipy \citep{2020NatMe..17..261V}
}

\bibliography{sabina}

@ARTICLE{Gaia2026,
       author ={{Gaia Collaboration} and {Brown}, A.~G.~A. and {Vallenari}, A. and {Sahlmann}, J. and {de Bruijne}, J.~H.~J. and {Prusti}, T. and {Arenou}, F. and {Babusiaux}, C. and {Bakker}, J. and {Barbier}, A. and {Biermann}, M. and {Creevey}, O.~L. and {Ducourant}, C. and {Evans}, D.~W. and {Eyer}, L. and {Jordi}, C. and {Klioner}, S.~A. and {Lammers}, U. and {Lindegren}, L. and {Luri}, X. and {Mignard}, F. and {Randich}, S. and {Sartoretti}, P. and {Smiljanic}, R. and {Tanga}, P. and {Teyssier}, D. and {Walton}, N.~A. and {Aerts}, C. and {Bailer-Jones}, C.~A.~L. and {Bastian}, U. and {Cropper}, M. and {Drimmel}, R. and {Hutton}, A. and {Jansen}, F. and {Katz}, D. and {Lattanzi}, M.~G. and {Nicolas}, C. and {Soubiran}, C. and {Th{\'e}venin}, F. and {van Leeuwen}, F. and {Andrae}, R. and {Audard}, M. and {Blomme}, R. and {Casta{\~n}eda}, J. and {De Angeli}, F. and {Fabricius}, C. and {Fouesneau}, M. and {Fr{\'e}mat}, Y. and {Galluccio}, L. and {Guerrier}, A. and {Heiter}, U. and {Masana}, E. and {Messineo}, R. and {Nienartowicz}, K. and {Pailler}, F. and {Panuzzo}, P. and {Roux}, W. and {Seabroke}, G.~M. and {Sordo}, R. and {Gracia-Abril}, G. and {Mora}, A. and {Portell}, J. and {Altmann}, M. and {Benson}, K. and {Berthier}, J. and {Burgess}, P.~W. and {Busonero}, D. and {Busso}, G. and {Cacciari}, C. and {C{\'a}novas}, H. and {Carrasco}, J.~M. and {Carry}, B. and {Cellino}, A. and {Cheek}, N. and {Clementini}, G. and {Damerdji}, Y. and {Davidson}, M. and {de Teodoro}, P. and {Delchambre}, L. and {Dell'Oro}, A. and {Fraile Garcia}, E. and {Garabato}, D. and {Garc{\'\i}a-Lario}, P. and {Garralda Torres}, N. and {Gavras}, P. and {Haigron}, R. and {Hambly}, N.~C. and {Harrison}, D.~L. and {Hatzidimitriou}, D. and {Hern{\'a}ndez}, J. and {Hestroffer}, D. and {Hodgkin}, S.~T. and {Holl}, B. and {Jamal}, S. and {Jevardat de Fombelle}, G. and {Jordan}, S. and {Krone-Martins}, A. and {Lanzafame}, A.~C. and {Lobel}, A. and {L{\"o}ffler}, W. and {Lorca}, A. and {Marchal}, O. and {Marrese}, P.~M. and {Moitinho}, A. and {Montegriffo}, P. and {Muinonen}, K. and {Nu{\~n}ez Campos}, M. and {Oreshina-Slezak}, I. and {Osborne}, P. and {Pancino}, E. and {Pauwels}, T. and {Recio-Blanco}, A. and {Riello}, M. and {Robin}, A.~C. and {Roegiers}, T. and {Sarro}, L.~M. and {Siopis}, C. and {Smith}, M. and {Sozzetti}, A. and {Utrilla}, E. and {Weingrill}, K. and {Zhao}, H. and {Abbas}, U. and {{\'A}brah{\'a}m}, P. and {Abreu Aramburu}, A. and {Ahmed}, S. and {Akhmetov}, V.~S. and {Alessi}, B. and {Almeida}, D. and {Altavilla}, G. and {{\'A}lvarez}, M.~A. and {Anders}, F. and {Anderson}, R.~I. and {Anglada Varela}, E. and {Antoja}, T. and {Baig}, S. and {Baines}, D. and {Bakaev}, N. and {Baker}, S.~G. and {Balaguer-N{\'u}{\~n}ez}, L. and {Balog}, Z. and {Barache}, C. and {Barbieri}, A. and {Barstow}, M.~A. and {Bartolom{\'e}}, S. and {Bashi}, D. and {Bassilana}, J.-L. and {Baudeau}, N. and {Becciani}, U. and {Bellas-Velidis}, I. and {Bellazzini}, M. and {Beordo}, W. and {Bernet}, M. and {Bertolotto}, C. and {Bertone}, S. and {Bianchi}, L. and {Binnenfeld}, A. and {Bland-Hawthorn}, J. and {Boch}, T. and {Boeche}, C. and {Boix Duran}, F. and {Bombrun}, A. and {Bossini}, D. and {Bouquillon}, S. and {Bragaglia}, A. and {Braine}, J. and {Bramante}, L. and {Breedt}, E. and {Brouillet}, N. and {Bucciarelli}, B. and {Butkevich}, A.~G. and {Buzzi}, R. and {Caballero}, I. and {Cabezas}, D. and {Caffau}, E. and {Cancelliere}, R. and {Cantat-Gaudin}, T. and {Cantero Mitjans}, C. and {Capilla Guilarte}, D. and {Carballo}, R. and {Carlucci}, T. and {Carnerero}, M.~I. and {Casamiquela}, L. and {Casey}, A.~R. and {Cassam-Chena{\"\i}}, G. and {Castellani}, M. and {Castro-Ginard}, A. and {Cesare}, V. and {Chamarthi}, S. and {Charlot}, P. and {Chaudet}, C. and {Chemin}, L. and {Chiavassa}, A. and {Chornay}, N. and {Chosson}, D. and {Chritin}, M. and {Cooper}, W.~J. and {Cornez}, T. and {Couanon}, A. and {Cowell}, S.},
        title = "{Gaia Data Release 4. Content and Properties}",
      journal = {arXiv e-prints},
         year = 2026,
        month = dec,
          eid = {arXiv:2612.06191},
        pages = {arXiv:2612.06191},
          doi = {10.48550/arXiv.2612.06191},
archivePrefix = {arXiv},
       eprint = {2612.06191},
 primaryClass = {astro-ph.IM},
       adsurl = {https://scixplorer.org/abs/2026arXiv261206191G}
}

@ARTICLE{Arenou2026,
       author = {{Arenou}, F. and {Panuzzo}, P. and {Leclerc}, N. and {Halbwachs}, J.-L. and {Faes}, S. and {Roux}, W. and {Bastian}, U. and {Gavras}, P. and {Steidelm{\"u}ller}, H. and {Klioner}, S. and {Gerlach}, E. and {Geyer}, R. and {Hern{\'a}ndez}, J. and {Ramos-Lerate}, M. and {Babusiaux}, C. and {Delisle}, J.-B. and {Holl}, B. and {Sahlmann}, J. and {S{\'e}gransan}, D. and {Damerdji}, Y. and {Bauchet}, N. and {Cassam-Chena{\"\i}}, G. and {Teyssier}, D. and {Barbier}, A. and {Mohamed}, D. and {Polidoro}, A. and {Pourbaix}, D.},
        title = "{Gaia DR4: Astrometric Binary Processing}",
      journal = {arXiv e-prints},
         year = 2026,
        month = dec,
          eid = {arXiv:2612.04623},
        pages = {arXiv:2612.04623},
          doi = {10.48550/arXiv.2612.04623},
archivePrefix = {arXiv},
       eprint = {2612.04623},
 primaryClass = {astro-ph.SR},
       adsurl = {https://scixplorer.org/abs/2026arXiv261204623A}
}

@ARTICLE{Distefano2026,
       author = {{Distefano}, E. and {Lanzafame}, A.~C. and {Lanza}, A.~F. and {Messina}, S. and {Pagano}, I. and {Audard}, M. and {Chaudet}, C. and {Chornay}, N. and {Holl}, B. and {Jevardat de Fombelle}, G. and {Mowlavi}, N. and {Nienartowicz}, K. and {Rimoldini}, L. and {Garc{\'\i}a-Lario}, P. and {Gavras}, P. and {Evans}, D.~W. and {Riello}, M. and {Eyer}, L.},
        title = "{Gaia Data Release 4: A galactic census of stellar magnetic activity}",
      journal = {arXiv e-prints},
         year = 2026,
        month = dec,
          eid = {arXiv:2612.02744},
        pages = {arXiv:2612.02744},
          doi = {10.48550/arXiv.2612.02744},
archivePrefix = {arXiv},
       eprint = {2612.02744},
 primaryClass = {astro-ph.SR},
       adsurl = {https://scixplorer.org/abs/2026arXiv261202744D}
}

@ARTICLE{2026ApJ..1002L..36P,
       author = {{Poon}, Michael and {Pham}, Dang and {Bryan}, Marta L. and {Rein}, Hanno and {Dong}, Jiayin},
        title = "{Stellar Separation Shapes Spin─Orbit Alignment in Visual Binaries}",
      journal = {\apjl},
         year = 2026,
        month = may,
       volume = {1002},
       number = {2},
          eid = {L36},
        pages = {L36},
          doi = {10.3847/2041-8213/ae61af},
archivePrefix = {arXiv},
       eprint = {2604.18921},
 primaryClass = {astro-ph.SR},
       adsurl = {https://scixplorer.org/abs/2026ApJ..1002L..36P}
}

@ARTICLE{2024ApJ...975..153S,
       author = {{Smith}, Chase L. and {Moe}, Maxwell and {Kratter}, Kaitlin M.},
        title = "{Spin─Orbit Alignment of Early-type Astrometric Binaries and the Origin of Slow Rotators}",
      journal = {\apj},
         year = 2024,
        month = nov,
       volume = {975},
       number = {1},
          eid = {153},
        pages = {153},
          doi = {10.3847/1538-4357/ad6dd2},
archivePrefix = {arXiv},
       eprint = {2408.05329},
 primaryClass = {astro-ph.SR},
       adsurl = {https://scixplorer.org/abs/2024ApJ...975..153S}
}

@ARTICLE{2024ApJ...975..149M,
       author = {{Marcussen}, Marcus L. and {Albrecht}, Simon H. and {Winn}, Joshua N. and {Su}, Yubo and {Lundkvist}, Mia S. and {Schlaufman}, Kevin C.},
        title = "{The BANANA Project. VII. High Eccentricity Predicts Spin─Orbit Misalignment in Binaries}",
      journal = {\apj},
         year = 2024,
        month = nov,
       volume = {975},
       number = {1},
          eid = {149},
        pages = {149},
          doi = {10.3847/1538-4357/ad75fa},
archivePrefix = {arXiv},
       eprint = {2408.03072},
 primaryClass = {astro-ph.SR},
       adsurl = {https://scixplorer.org/abs/2024ApJ...975..149M}
}

@INPROCEEDINGS{2023ASPC..534..275O,
       author = {{Offner}, S.~S.~R. and {Moe}, M. and {Kratter}, K.~M. and {Sadavoy}, S.~I. and {Jensen}, E.~L.~N. and {Tobin}, J.~J.},
        title = "{The Origin and Evolution of Multiple Star Systems}",
    booktitle = {Protostars and Planets VII},
         year = 2023,
       editor = {{Inutsuka}, S. and {Aikawa}, Y. and {Muto}, T. and {Tomida}, K. and {Tamura}, M.},
       series = {Astronomical Society of the Pacific Conference Series},
       volume = {534},
        month = jul,
    publisher = {ASP},
        pages = {275},
          doi = {10.48550/arXiv.2203.10066},
archivePrefix = {arXiv},
       eprint = {2203.10066},
 primaryClass = {astro-ph.SR},
       adsurl = {https://scixplorer.org/abs/2023ASPC..534..275O}
}

@ARTICLE{2023MNRAS.521L...1B,
       author = {{Ball}, Warrick H. and {Triaud}, Amaury H.~M.~J. and {Hatt}, Emily and {Nielsen}, Martin B. and {Chaplin}, William J.},
        title = "{Projected spin-orbit alignments from Kepler asteroseismology and Gaia astrometry}",
      journal = {\mnras},
         year = 2023,
        month = jun,
       volume = {521},
       number = {1},
        pages = {L1-L4},
          doi = {10.1093/mnrasl/slad012},
archivePrefix = {arXiv},
       eprint = {2301.10308},
 primaryClass = {astro-ph.SR},
       adsurl = {https://scixplorer.org/abs/2023MNRAS.521L...1B}
}

@ARTICLE{2023A&A...674A..34G,
       author = {{Gaia Collaboration} and {Arenou}, F. and {Babusiaux}, C. and {Barstow}, M.~A. and {Faigler}, S. and {Jorissen}, A. and {Kervella}, P. and {Mazeh}, T. and {Mowlavi}, N. and {Panuzzo}, P. and {Sahlmann}, J. and {Shahaf}, S. and {Sozzetti}, A. and {Bauchet}, N. and {Damerdji}, Y. and {Gavras}, P. and {Giacobbe}, P. and {Gosset}, E. and {Halbwachs}, J.-L. and {Holl}, B. and {Lattanzi}, M.~G. and {Leclerc}, N. and {Morel}, T. and {Pourbaix}, D. and {Re Fiorentin}, P. and {Sadowski}, G. and {S{\'e}gransan}, D. and {Siopis}, C. and {Teyssier}, D. and {Zwitter}, T. and {Planquart}, L. and {Brown}, A.~G.~A. and {Vallenari}, A. and {Prusti}, T. and {de Bruijne}, J.~H.~J. and {Biermann}, M. and {Creevey}, O.~L. and {Ducourant}, C. and {Evans}, D.~W. and {Eyer}, L. and {Guerra}, R. and {Hutton}, A. and {Jordi}, C. and {Klioner}, S.~A. and {Lammers}, U.~L. and {Lindegren}, L. and {Luri}, X. and {Mignard}, F. and {Panem}, C. and {Randich}, S. and {Sartoretti}, P. and {Soubiran}, C. and {Tanga}, P. and {Walton}, N.~A. and {Bailer-Jones}, C.~A.~L. and {Bastian}, U. and {Drimmel}, R. and {Jansen}, F. and {Katz}, D. and {van Leeuwen}, F. and {Bakker}, J. and {Cacciari}, C. and {Casta{\~n}eda}, J. and {De Angeli}, F. and {Fabricius}, C. and {Fouesneau}, M. and {Fr{\'e}mat}, Y. and {Galluccio}, L. and {Guerrier}, A. and {Heiter}, U. and {Masana}, E. and {Messineo}, R. and {Nicolas}, C. and {Nienartowicz}, K. and {Pailler}, F. and {Riclet}, F. and {Roux}, W. and {Seabroke}, G.~M. and {Sordo}, R. and {Th{\'e}venin}, F. and {Gracia-Abril}, G. and {Portell}, J. and {Altmann}, M. and {Andrae}, R. and {Audard}, M. and {Bellas-Velidis}, I. and {Benson}, K. and {Berthier}, J. and {Blomme}, R. and {Burgess}, P.~W. and {Busonero}, D. and {Busso}, G. and {C{\'a}novas}, H. and {Carry}, B. and {Cellino}, A. and {Cheek}, N. and {Clementini}, G. and {Davidson}, M. and {de Teodoro}, P. and {Nu{\~n}ez Campos}, M. and {Delchambre}, L. and {Dell'Oro}, A. and {Esquej}, P. and {Fern{\'a}ndez-Hern{\'a}ndez}, J. and {Fraile}, E. and {Garabato}, D. and {Garc{\'\i}a-Lario}, P. and {Haigron}, R. and {Hambly}, N.~C. and {Harrison}, D.~L. and {Hern{\'a}ndez}, J. and {Hestroffer}, D. and {Hodgkin}, S.~T. and {Jan{\ss}en}, K. and {Jevardat de Fombelle}, G. and {Jordan}, S. and {Krone-Martins}, A. and {Lanzafame}, A.~C. and {L{\"o}ffler}, W. and {Marchal}, O. and {Marrese}, P.~M. and {Moitinho}, A. and {Muinonen}, K. and {Osborne}, P. and {Pancino}, E. and {Pauwels}, T. and {Recio-Blanco}, A. and {Reyl{\'e}}, C. and {Riello}, M. and {Rimoldini}, L. and {Roegiers}, T. and {Rybizki}, J. and {Sarro}, L.~M. and {Smith}, M. and {Utrilla}, E. and {van Leeuwen}, M. and {Abbas}, U. and {{\'A}brah{\'a}m}, P. and {Abreu Aramburu}, A. and {Aerts}, C. and {Aguado}, J.~J. and {Ajaj}, M. and {Aldea-Montero}, F. and {Altavilla}, G. and {{\'A}lvarez}, M.~A. and {Alves}, J. and {Anders}, F. and {Anderson}, R.~I. and {Anglada Varela}, E. and {Antoja}, T. and {Baines}, D. and {Baker}, S.~G. and {Balaguer-N{\'u}{\~n}ez}, L. and {Balbinot}, E. and {Balog}, Z. and {Barache}, C. and {Barbato}, D. and {Barros}, M. and {Bartolom{\'e}}, S. and {Bassilana}, J.-L. and {Becciani}, U. and {Bellazzini}, M. and {Berihuete}, A. and {Bernet}, M. and {Bertone}, S. and {Bianchi}, L. and {Binnenfeld}, A. and {Blanco-Cuaresma}, S. and {Blazere}, A. and {Boch}, T. and {Bombrun}, A. and {Bossini}, D. and {Bouquillon}, S. and {Bragaglia}, A. and {Bramante}, L. and {Breedt}, E. and {Bressan}, A. and {Brouillet}, N. and {Brugaletta}, E. and {Bucciarelli}, B. and {Burlacu}, A. and {Butkevich}, A.~G. and {Buzzi}, R. and {Caffau}, E. and {Cancelliere}, R. and {Cantat-Gaudin}, T. and {Carballo}, R. and {Carlucci}, T. and {Carnerero}, M.~I. and {Carrasco}, J.~M. and {Casamiquela}, L. and {Castellani}, M. and {Castro-Ginard}, A. and {Chaoul}, L. and {Charlot}, P. and {Chemin}, L. and {Chiaramida}, V. and {Chiavassa}, A. and {Chornay}, N. and {Comoretto}, G.},
        title = "{Gaia Data Release 3. Stellar multiplicity, a teaser for the hidden treasure}",
      journal = {\aap},
         year = 2023,
        month = jun,
       volume = {674},
          eid = {A34},
        pages = {A34},
          doi = {10.1051/0004-6361/202243782},
archivePrefix = {arXiv},
       eprint = {2206.05595},
 primaryClass = {astro-ph.SR},
       adsurl = {https://scixplorer.org/abs/2023A&A...674A..34G}
}

@ARTICLE{2023A&A...674A...9H,
       author = {{Halbwachs}, Jean-Louis and {Pourbaix}, Dimitri and {Arenou}, Fr{\'e}d{\'e}ric and {Galluccio}, Laurent and {Guillout}, Patrick and {Bauchet}, Nathalie and {Marchal}, Olivier and {Sadowski}, Gilles and {Teyssier}, David},
        title = "{Gaia Data Release 3. Astrometric binary star processing}",
      journal = {\aap},
         year = 2023,
        month = jun,
       volume = {674},
          eid = {A9},
        pages = {A9},
          doi = {10.1051/0004-6361/202243969},
archivePrefix = {arXiv},
       eprint = {2206.05726},
 primaryClass = {astro-ph.SR},
       adsurl = {https://scixplorer.org/abs/2023A&A...674A...9H}
}

@ARTICLE{2023A&A...674A...1G,
       author = {{Gaia Collaboration} and {Vallenari}, A. and {Brown}, A.~G.~A. and {Prusti}, T. and {de Bruijne}, J.~H.~J. and {Arenou}, F. and {Babusiaux}, C. and {Biermann}, M. and {Creevey}, O.~L. and {Ducourant}, C. and {Evans}, D.~W. and {Eyer}, L. and {Guerra}, R. and {Hutton}, A. and {Jordi}, C. and {Klioner}, S.~A. and {Lammers}, U.~L. and {Lindegren}, L. and {Luri}, X. and {Mignard}, F. and {Panem}, C. and {Pourbaix}, D. and {Randich}, S. and {Sartoretti}, P. and {Soubiran}, C. and {Tanga}, P. and {Walton}, N.~A. and {Bailer-Jones}, C.~A.~L. and {Bastian}, U. and {Drimmel}, R. and {Jansen}, F. and {Katz}, D. and {Lattanzi}, M.~G. and {van Leeuwen}, F. and {Bakker}, J. and {Cacciari}, C. and {Casta{\~n}eda}, J. and {De Angeli}, F. and {Fabricius}, C. and {Fouesneau}, M. and {Fr{\'e}mat}, Y. and {Galluccio}, L. and {Guerrier}, A. and {Heiter}, U. and {Masana}, E. and {Messineo}, R. and {Mowlavi}, N. and {Nicolas}, C. and {Nienartowicz}, K. and {Pailler}, F. and {Panuzzo}, P. and {Riclet}, F. and {Roux}, W. and {Seabroke}, G.~M. and {Sordo}, R. and {Th{\'e}venin}, F. and {Gracia-Abril}, G. and {Portell}, J. and {Teyssier}, D. and {Altmann}, M. and {Andrae}, R. and {Audard}, M. and {Bellas-Velidis}, I. and {Benson}, K. and {Berthier}, J. and {Blomme}, R. and {Burgess}, P.~W. and {Busonero}, D. and {Busso}, G. and {C{\'a}novas}, H. and {Carry}, B. and {Cellino}, A. and {Cheek}, N. and {Clementini}, G. and {Damerdji}, Y. and {Davidson}, M. and {de Teodoro}, P. and {Nu{\~n}ez Campos}, M. and {Delchambre}, L. and {Dell'Oro}, A. and {Esquej}, P. and {Fern{\'a}ndez-Hern{\'a}ndez}, J. and {Fraile}, E. and {Garabato}, D. and {Garc{\'\i}a-Lario}, P. and {Gosset}, E. and {Haigron}, R. and {Halbwachs}, J.-L. and {Hambly}, N.~C. and {Harrison}, D.~L. and {Hern{\'a}ndez}, J. and {Hestroffer}, D. and {Hodgkin}, S.~T. and {Holl}, B. and {Jan{\ss}en}, K. and {Jevardat de Fombelle}, G. and {Jordan}, S. and {Krone-Martins}, A. and {Lanzafame}, A.~C. and {L{\"o}ffler}, W. and {Marchal}, O. and {Marrese}, P.~M. and {Moitinho}, A. and {Muinonen}, K. and {Osborne}, P. and {Pancino}, E. and {Pauwels}, T. and {Recio-Blanco}, A. and {Reyl{\'e}}, C. and {Riello}, M. and {Rimoldini}, L. and {Roegiers}, T. and {Rybizki}, J. and {Sarro}, L.~M. and {Siopis}, C. and {Smith}, M. and {Sozzetti}, A. and {Utrilla}, E. and {van Leeuwen}, M. and {Abbas}, U. and {{\'A}brah{\'a}m}, P. and {Abreu Aramburu}, A. and {Aerts}, C. and {Aguado}, J.~J. and {Ajaj}, M. and {Aldea-Montero}, F. and {Altavilla}, G. and {{\'A}lvarez}, M.~A. and {Alves}, J. and {Anders}, F. and {Anderson}, R.~I. and {Anglada Varela}, E. and {Antoja}, T. and {Baines}, D. and {Baker}, S.~G. and {Balaguer-N{\'u}{\~n}ez}, L. and {Balbinot}, E. and {Balog}, Z. and {Barache}, C. and {Barbato}, D. and {Barros}, M. and {Barstow}, M.~A. and {Bartolom{\'e}}, S. and {Bassilana}, J.-L. and {Bauchet}, N. and {Becciani}, U. and {Bellazzini}, M. and {Berihuete}, A. and {Bernet}, M. and {Bertone}, S. and {Bianchi}, L. and {Binnenfeld}, A. and {Blanco-Cuaresma}, S. and {Blazere}, A. and {Boch}, T. and {Bombrun}, A. and {Bossini}, D. and {Bouquillon}, S. and {Bragaglia}, A. and {Bramante}, L. and {Breedt}, E. and {Bressan}, A. and {Brouillet}, N. and {Brugaletta}, E. and {Bucciarelli}, B. and {Burlacu}, A. and {Butkevich}, A.~G. and {Buzzi}, R. and {Caffau}, E. and {Cancelliere}, R. and {Cantat-Gaudin}, T. and {Carballo}, R. and {Carlucci}, T. and {Carnerero}, M.~I. and {Carrasco}, J.~M. and {Casamiquela}, L. and {Castellani}, M. and {Castro-Ginard}, A. and {Chaoul}, L. and {Charlot}, P. and {Chemin}, L. and {Chiaramida}, V. and {Chiavassa}, A. and {Chornay}, N. and {Comoretto}, G. and {Contursi}, G. and {Cooper}, W.~J. and {Cornez}, T. and {Cowell}, S. and {Crifo}, F. and {Cropper}, M. and {Crosta}, M. and {Crowley}, C. and {Dafonte}, C. and {Dapergolas}, A. and {David}, M. and {David}, P. and {de Laverny}, P. and {De Luise}, F. and {De March}, R.},
        title = "{Gaia Data Release 3. Summary of the content and survey properties}",
      journal = {\aap},
         year = 2023,
        month = jun,
       volume = {674},
          eid = {A1},
        pages = {A1},
          doi = {10.1051/0004-6361/202243940},
archivePrefix = {arXiv},
       eprint = {2208.00211},
 primaryClass = {astro-ph.GA},
       adsurl = {https://scixplorer.org/abs/2023A&A...674A...1G}
}

@ARTICLE{2022PASP..134h2001A,
       author = {{Albrecht}, Simon H. and {Dawson}, Rebekah I. and {Winn}, Joshua N.},
        title = "{Stellar Obliquities in Exoplanetary Systems}",
      journal = {\pasp},
         year = 2022,
        month = aug,
       volume = {134},
       number = {1038},
          eid = {082001},
        pages = {082001},
          doi = {10.1088/1538-3873/ac6c09},
archivePrefix = {arXiv},
       eprint = {2203.05460},
 primaryClass = {astro-ph.EP},
       adsurl = {https://scixplorer.org/abs/2022PASP..134h2001A}
}

@ARTICLE{2022ApJ...933..227M,
       author = {{Marcussen}, Marcus L. and {Albrecht}, Simon H.},
        title = "{The BANANA Project. VI. Close Double Stars are Well Aligned with Noticeable Exceptions; Results from an Ensemble Study Using Apsidal Motion and Rossiter-McLaughlin Measurements}",
      journal = {\apj},
         year = 2022,
        month = jul,
       volume = {933},
       number = {2},
          eid = {227},
        pages = {227},
          doi = {10.3847/1538-4357/ac75c2},
archivePrefix = {arXiv},
       eprint = {2112.00824},
 primaryClass = {astro-ph.SR},
       adsurl = {https://scixplorer.org/abs/2022ApJ...933..227M}
}

@ARTICLE{2020A&A...636A..43N,
       author = {{N{\`e}mec}, N.-E. and {Shapiro}, A.~I. and {Krivova}, N.~A. and {Solanki}, S.~K. and {Tagirov}, R.~V. and {Cameron}, R.~H. and {Dreizler}, S.},
        title = "{Power spectra of solar brightness variations at various inclinations}",
      journal = {\aap},
         year = 2020,
        month = apr,
       volume = {636},
          eid = {A43},
        pages = {A43},
          doi = {10.1051/0004-6361/202037588},
archivePrefix = {arXiv},
       eprint = {2002.10895},
 primaryClass = {astro-ph.SR},
       adsurl = {https://scixplorer.org/abs/2020A&A...636A..43N}
}

@ARTICLE{2020AJ....159...81M,
       author = {{Masuda}, Kento and {Winn}, Joshua N.},
        title = "{On the Inference of a Star's Inclination Angle from its Rotation Velocity and Projected Rotation Velocity}",
      journal = {\aj},
         year = 2020,
        month = mar,
       volume = {159},
       number = {3},
          eid = {81},
        pages = {81},
          doi = {10.3847/1538-3881/ab65be},
archivePrefix = {arXiv},
       eprint = {2001.04973},
 primaryClass = {astro-ph.IM},
       adsurl = {https://scixplorer.org/abs/2020AJ....159...81M}
}

@ARTICLE{2018MNRAS.475.5618B,
       author = {{Bate}, Matthew R.},
        title = "{On the diversity and statistical properties of protostellar discs}",
      journal = {\mnras},
         year = 2018,
        month = apr,
       volume = {475},
       number = {4},
        pages = {5618-5658},
          doi = {10.1093/mnras/sty169},
archivePrefix = {arXiv},
       eprint = {1801.07721},
 primaryClass = {astro-ph.SR},
       adsurl = {https://scixplorer.org/abs/2018MNRAS.475.5618B}
}

@ARTICLE{Gaia2016,
       author = {{Gaia Collaboration} and {Prusti}, T. and {de Bruijne}, J.~H.~J. and {Brown}, A.~G.~A. and {Vallenari}, A. and {Babusiaux}, C. and {Bailer-Jones}, C.~A.~L. and {Bastian}, U. and {Biermann}, M. and {Evans}, D.~W. and {Eyer}, L. and {Jansen}, F. and {Jordi}, C. and {Klioner}, S.~A. and {Lammers}, U. and {Lindegren}, L. and {Luri}, X. and {Mignard}, F. and {Milligan}, D.~J. and {Panem}, C. and {Poinsignon}, V. and {Pourbaix}, D. and {Randich}, S. and {Sarri}, G. and {Sartoretti}, P. and {Siddiqui}, H.~I. and {Soubiran}, C. and {Valette}, V. and {van Leeuwen}, F. and {Walton}, N.~A. and {Aerts}, C. and {Arenou}, F. and {Cropper}, M. and {Drimmel}, R. and {H{\o}g}, E. and {Katz}, D. and {Lattanzi}, M.~G. and {O'Mullane}, W. and {Grebel}, E.~K. and {Holland}, A.~D. and {Huc}, C. and {Passot}, X. and {Bramante}, L. and {Cacciari}, C. and {Casta{\~n}eda}, J. and {Chaoul}, L. and {Cheek}, N. and {De Angeli}, F. and {Fabricius}, C. and {Guerra}, R. and {Hern{\'a}ndez}, J. and {Jean-Antoine-Piccolo}, A. and {Masana}, E. and {Messineo}, R. and {Mowlavi}, N. and {Nienartowicz}, K. and {Ord{\'o}{\~n}ez-Blanco}, D. and {Panuzzo}, P. and {Portell}, J. and {Richards}, P.~J. and {Riello}, M. and {Seabroke}, G.~M. and {Tanga}, P. and {Th{\'e}venin}, F. and {Torra}, J. and {Els}, S.~G. and {Gracia-Abril}, G. and {Comoretto}, G. and {Garcia-Reinaldos}, M. and {Lock}, T. and {Mercier}, E. and {Altmann}, M. and {Andrae}, R. and {Astraatmadja}, T.~L. and {Bellas-Velidis}, I. and {Benson}, K. and {Berthier}, J. and {Blomme}, R. and {Busso}, G. and {Carry}, B. and {Cellino}, A. and {Clementini}, G. and {Cowell}, S. and {Creevey}, O. and {Cuypers}, J. and {Davidson}, M. and {De Ridder}, J. and {de Torres}, A. and {Delchambre}, L. and {Dell'Oro}, A. and {Ducourant}, C. and {Fr{\'e}mat}, Y. and {Garc{\'\i}a-Torres}, M. and {Gosset}, E. and {Halbwachs}, J.-L. and {Hambly}, N.~C. and {Harrison}, D.~L. and {Hauser}, M. and {Hestroffer}, D. and {Hodgkin}, S.~T. and {Huckle}, H.~E. and {Hutton}, A. and {Jasniewicz}, G. and {Jordan}, S. and {Kontizas}, M. and {Korn}, A.~J. and {Lanzafame}, A.~C. and {Manteiga}, M. and {Moitinho}, A. and {Muinonen}, K. and {Osinde}, J. and {Pancino}, E. and {Pauwels}, T. and {Petit}, J.-M. and {Recio-Blanco}, A. and {Robin}, A.~C. and {Sarro}, L.~M. and {Siopis}, C. and {Smith}, M. and {Smith}, K.~W. and {Sozzetti}, A. and {Thuillot}, W. and {van Reeven}, W. and {Viala}, Y. and {Abbas}, U. and {Abreu Aramburu}, A. and {Accart}, S. and {Aguado}, J.~J. and {Allan}, P.~M. and {Allasia}, W. and {Altavilla}, G. and {{\'A}lvarez}, M.~A. and {Alves}, J. and {Anderson}, R.~I. and {Andrei}, A.~H. and {Anglada Varela}, E. and {Antiche}, E. and {Antoja}, T. and {Ant{\'o}n}, S. and {Arcay}, B. and {Atzei}, A. and {Ayache}, L. and {Bach}, N. and {Baker}, S.~G. and {Balaguer-N{\'u}{\~n}ez}, L. and {Barache}, C. and {Barata}, C. and {Barbier}, A. and {Barblan}, F. and {Baroni}, M. and {Barrado y Navascu{\'e}s}, D. and {Barros}, M. and {Barstow}, M.~A. and {Becciani}, U. and {Bellazzini}, M. and {Bellei}, G. and {Bello Garc{\'\i}a}, A. and {Belokurov}, V. and {Bendjoya}, P. and {Berihuete}, A. and {Bianchi}, L. and {Bienaym{\'e}}, O. and {Billebaud}, F. and {Blagorodnova}, N. and {Blanco-Cuaresma}, S. and {Boch}, T. and {Bombrun}, A. and {Borrachero}, R. and {Bouquillon}, S. and {Bourda}, G. and {Bouy}, H. and {Bragaglia}, A. and {Breddels}, M.~A. and {Brouillet}, N. and {Br{\"u}semeister}, T. and {Bucciarelli}, B. and {Budnik}, F. and {Burgess}, P. and {Burgon}, R. and {Burlacu}, A. and {Busonero}, D. and {Buzzi}, R. and {Caffau}, E. and {Cambras}, J. and {Campbell}, H. and {Cancelliere}, R. and {Cantat-Gaudin}, T. and {Carlucci}, T. and {Carrasco}, J.~M. and {Castellani}, M. and {Charlot}, P. and {Charnas}, J. and {Charvet}, P. and {Chassat}, F. and {Chiavassa}, A. and {Clotet}, M. and {Cocozza}, G. and {Collins}, R.~S. and {Collins}, P. and {Costigan}, G.},
        title = "{The Gaia mission}",
      journal = {\aap},
         year = 2016,
        month = nov,
       volume = {595},
          eid = {A1},
        pages = {A1},
          doi = {10.1051/0004-6361/201629272},
archivePrefix = {arXiv},
       eprint = {1609.04153},
 primaryClass = {astro-ph.IM},
       adsurl = {https://scixplorer.org/abs/2016A&A...595A...1G}
}

@ARTICLE{2016ApJ...827L..11O,
       author = {{Offner}, Stella S.~R. and {Dunham}, Michael M. and {Lee}, Katherine I. and {Arce}, H{\'e}ctor G. and {Fielding}, Drummond B.},
        title = "{The Turbulent Origin of Outflow and Spin Misalignment in Multiple Star Systems}",
      journal = {\apjl},
         year = 2016,
        month = aug,
       volume = {827},
       number = {1},
          eid = {L11},
        pages = {L11},
          doi = {10.3847/2041-8205/827/1/L11},
archivePrefix = {arXiv},
       eprint = {1606.08445},
 primaryClass = {astro-ph.SR},
       adsurl = {https://scixplorer.org/abs/2016ApJ...827L..11O}
}

@ARTICLE{2015ApJ...801....3M,
       author = {{Mazeh}, Tsevi and {Perets}, Hagai B. and {McQuillan}, Amy and {Goldstein}, Eyal S.},
        title = "{Photometric Amplitude Distribution of Stellar Rotation of KOIs{\textemdash}Indication for Spin-Orbit Alignment of Cool Stars and High Obliquity for Hot Stars}",
      journal = {\apj},
         year = 2015,
        month = mar,
       volume = {801},
       number = {1},
          eid = {3},
        pages = {3},
          doi = {10.1088/0004-637X/801/1/3},
archivePrefix = {arXiv},
       eprint = {1501.01288},
 primaryClass = {astro-ph.EP},
       adsurl = {https://scixplorer.org/abs/2015ApJ...801....3M}
}

@ARTICLE{2010MNRAS.401.1505B,
       author = {{Bate}, M.~R. and {Lodato}, G. and {Pringle}, J.~E.},
        title = "{Chaotic star formation and the alignment of stellar rotation with disc and planetary orbital axes}",
      journal = {\mnras},
         year = 2010,
        month = jan,
       volume = {401},
       number = {3},
        pages = {1505-1513},
          doi = {10.1111/j.1365-2966.2009.15773.x},
archivePrefix = {arXiv},
       eprint = {0909.4255},
 primaryClass = {astro-ph.SR},
       adsurl = {https://scixplorer.org/abs/2010MNRAS.401.1505B}
}

@ARTICLE{2009Natur.461..373A,
       author = {{Albrecht}, Simon and {Reffert}, Sabine and {Snellen}, Ignas A.~G. and {Winn}, Joshua N.},
        title = "{Misaligned spin and orbital axes cause the anomalous precession of DI Herculis}",
      journal = {\nat},
         year = 2009,
        month = sep,
       volume = {461},
       number = {7262},
        pages = {373-376},
          doi = {10.1038/nature08408},
archivePrefix = {arXiv},
       eprint = {0909.2861},
 primaryClass = {astro-ph.SR},
       adsurl = {https://scixplorer.org/abs/2009Natur.461..373A}
}

@ARTICLE{1994AJ....107..306H,
       author = {{Hale}, A.},
        title = "{Orbital CoPlanetary in Solar-Type Binary Systems: Implications for Planetary System Formation and Detection}",
      journal = {\aj},
         year = 1994,
        month = jan,
       volume = {107},
        pages = {306},
          doi = {10.1086/116855},
       adsurl = {https://scixplorer.org/abs/1994AJ....107..306H}
}

@ARTICLE{1981A&A....99..126H,
       author = {{Hut}, P.},
        title = "{Tidal evolution in close binary systems.}",
      journal = {\aap},
         year = 1981,
        month = jun,
       volume = {99},
        pages = {126-140},
       adsurl = {https://scixplorer.org/abs/1981A&A....99..126H}
}

@ARTICLE{1977A&A....57..383Z,
       author = {{Zahn}, J.-P.},
        title = "{Tidal friction in close binary systems.}",
      journal = {\aap},
         year = 1977,
        month = may,
       volume = {57},
        pages = {383-394},
       adsurl = {https://scixplorer.org/abs/1977A&A....57..383Z}
}

@ARTICLE{2013A&A...558A..33A,
       author = {{Astropy Collaboration} and {Robitaille}, Thomas P. and
         {Tollerud}, Erik J. and {Greenfield}, Perry and {Droettboom}, Michael and
         {Bray}, Erik and {Aldcroft}, Tom and {Davis}, Matt and
         {Ginsburg}, Adam and {Price-Whelan}, Adrian M. and
         {Kerzendorf}, Wolfgang E. and {Conley}, Alexander and {Crighton}, Neil and
         {Barbary}, Kyle and {Muna}, Demitri and {Ferguson}, Henry and
         {Grollier}, Fr{\'e}d{\'e}ric and {Parikh}, Madhura M. and
         {Nair}, Prasanth H. and {Unther}, Hans M. and {Deil}, Christoph and
         {Woillez}, Julien and {Conseil}, Simon and {Kramer}, Roban and
         {Turner}, James E.~H. and {Singer}, Leo and {Fox}, Ryan and
         {Weaver}, Benjamin A. and {Zabalza}, Victor and {Edwards}, Zachary I. and
         {Azalee Bostroem}, K. and {Burke}, D.~J. and {Casey}, Andrew R. and
         {Crawford}, Steven M. and {Dencheva}, Nadia and {Ely}, Justin and
         {Jenness}, Tim and {Labrie}, Kathleen and {Lim}, Pey Lian and
         {Pierfederici}, Francesco and {Pontzen}, Andrew and {Ptak}, Andy and
         {Refsdal}, Brian and {Servillat}, Mathieu and {Streicher}, Ole},
        title = "{Astropy: A community Python package for astronomy}",
      journal = {\aap},
         year = "2013",
        month = "Oct",
       volume = {558},
          eid = {A33},
        pages = {A33},
          doi = {10.1051/0004-6361/201322068},
archivePrefix = {arXiv},
       eprint = {1307.6212},
 primaryClass = {astro-ph.IM},
       adsurl = {https://ui.adsabs.harvard.edu/abs/2013A&A...558A..33A}
}

@ARTICLE{2018AJ....156..123A,
       author = {{Astropy Collaboration} and {Price-Whelan}, A.~M. and {Sip{\H{o}}cz}, B.~M. and {G{\"u}nther}, H.~M. and {Lim}, P.~L. and {Crawford}, S.~M. and {Conseil}, S. and {Shupe}, D.~L. and {Craig}, M.~W. and {Dencheva}, N. and {Ginsburg}, A. and {VanderPlas}, J.~T. and {Bradley}, L.~D. and {P{\'e}rez-Su{\'a}rez}, D. and {de Val-Borro}, M. and {Aldcroft}, T.~L. and {Cruz}, K.~L. and {Robitaille}, T.~P. and {Tollerud}, E.~J. and {Ardelean}, C. and {Babej}, T. and {Bach}, Y.~P. and {Bachetti}, M. and {Bakanov}, A.~V. and {Bamford}, S.~P. and {Barentsen}, G. and {Barmby}, P. and {Baumbach}, A. and {Berry}, K.~L. and {Biscani}, F. and {Boquien}, M. and {Bostroem}, K.~A. and {Bouma}, L.~G. and {Brammer}, G.~B. and {Bray}, E.~M. and {Breytenbach}, H. and {Buddelmeijer}, H. and {Burke}, D.~J. and {Calderone}, G. and {Cano Rodr{\'\i}guez}, J.~L. and {Cara}, M. and {Cardoso}, J.~V.~M. and {Cheedella}, S. and {Copin}, Y. and {Corrales}, L. and {Crichton}, D. and {D'Avella}, D. and {Deil}, C. and {Depagne}, {\'E}. and {Dietrich}, J.~P. and {Donath}, A. and {Droettboom}, M. and {Earl}, N. and {Erben}, T. and {Fabbro}, S. and {Ferreira}, L.~A. and {Finethy}, T. and {Fox}, R.~T. and {Garrison}, L.~H. and {Gibbons}, S.~L.~J. and {Goldstein}, D.~A. and {Gommers}, R. and {Greco}, J.~P. and {Greenfield}, P. and {Groener}, A.~M. and {Grollier}, F. and {Hagen}, A. and {Hirst}, P. and {Homeier}, D. and {Horton}, A.~J. and {Hosseinzadeh}, G. and {Hu}, L. and {Hunkeler}, J.~S. and {Ivezi{\'c}}, {\v{Z}}. and {Jain}, A. and {Jenness}, T. and {Kanarek}, G. and {Kendrew}, S. and {Kern}, N.~S. and {Kerzendorf}, W.~E. and {Khvalko}, A. and {King}, J. and {Kirkby}, D. and {Kulkarni}, A.~M. and {Kumar}, A. and {Lee}, A. and {Lenz}, D. and {Littlefair}, S.~P. and {Ma}, Z. and {Macleod}, D.~M. and {Mastropietro}, M. and {McCully}, C. and {Montagnac}, S. and {Morris}, B.~M. and {Mueller}, M. and {Mumford}, S.~J. and {Muna}, D. and {Murphy}, N.~A. and {Nelson}, S. and {Nguyen}, G.~H. and {Ninan}, J.~P. and {N{\"o}the}, M. and {Ogaz}, S. and {Oh}, S. and {Parejko}, J.~K. and {Parley}, N. and {Pascual}, S. and {Patil}, R. and {Patil}, A.~A. and {Plunkett}, A.~L. and {Prochaska}, J.~X. and {Rastogi}, T. and {Reddy Janga}, V. and {Sabater}, J. and {Sakurikar}, P. and {Seifert}, M. and {Sherbert}, L.~E. and {Sherwood-Taylor}, H. and {Shih}, A.~Y. and {Sick}, J. and {Silbiger}, M.~T. and {Singanamalla}, S. and {Singer}, L.~P. and {Sladen}, P.~H. and {Sooley}, K.~A. and {Sornarajah}, S. and {Streicher}, O. and {Teuben}, P. and {Thomas}, S.~W. and {Tremblay}, G.~R. and {Turner}, J.~E.~H. and {Terr{\'o}n}, V. and {van Kerkwijk}, M.~H. and {de la Vega}, A. and {Watkins}, L.~L. and {Weaver}, B.~A. and {Whitmore}, J.~B. and {Woillez}, J. and {Zabalza}, V. and {Astropy Contributors}},
        title = "{The Astropy Project: Building an Open-science Project and Status of the v2.0 Core Package}",
      journal = {\aj},
         year = 2018,
        month = sep,
       volume = {156},
       number = {3},
          eid = {123},
        pages = {123},
          doi = {10.3847/1538-3881/aabc4f},
archivePrefix = {arXiv},
       eprint = {1801.02634},
 primaryClass = {astro-ph.IM},
       adsurl = {https://ui.adsabs.harvard.edu/abs/2018AJ....156..123A}
}

@ARTICLE{2022ApJ...935..167A,
       author = {{Astropy Collaboration} and {Price-Whelan}, Adrian M. and {Lim}, Pey Lian and {Earl}, Nicholas and {Starkman}, Nathaniel and {Bradley}, Larry and {Shupe}, David L. and {Patil}, Aarya A. and {Corrales}, Lia and {Brasseur}, C.~E. and {N{\"o}the}, Maximilian and {Donath}, Axel and {Tollerud}, Erik and {Morris}, Brett M. and {Ginsburg}, Adam and {Vaher}, Eero and {Weaver}, Benjamin A. and {Tocknell}, James and {Jamieson}, William and {van Kerkwijk}, Marten H. and {Robitaille}, Thomas P. and {Merry}, Bruce and {Bachetti}, Matteo and {G{\"u}nther}, H. Moritz and {Aldcroft}, Thomas L. and {Alvarado-Montes}, Jaime A. and {Archibald}, Anne M. and {B{\'o}di}, Attila and {Bapat}, Shreyas and {Barentsen}, Geert and {Baz{\'a}n}, Juanjo and {Biswas}, Manish and {Boquien}, M{\'e}d{\'e}ric and {Burke}, D.~J. and {Cara}, Daria and {Cara}, Mihai and {Conroy}, Kyle E. and {Conseil}, Simon and {Craig}, Matthew W. and {Cross}, Robert M. and {Cruz}, Kelle L. and {D'Eugenio}, Francesco and {Dencheva}, Nadia and {Devillepoix}, Hadrien A.~R. and {Dietrich}, J{\"o}rg P. and {Eigenbrot}, Arthur Davis and {Erben}, Thomas and {Ferreira}, Leonardo and {Foreman-Mackey}, Daniel and {Fox}, Ryan and {Freij}, Nabil and {Garg}, Suyog and {Geda}, Robel and {Glattly}, Lauren and {Gondhalekar}, Yash and {Gordon}, Karl D. and {Grant}, David and {Greenfield}, Perry and {Groener}, Austen M. and {Guest}, Steve and {Gurovich}, Sebastian and {Handberg}, Rasmus and {Hart}, Akeem and {Hatfield-Dodds}, Zac and {Homeier}, Derek and {Hosseinzadeh}, Griffin and {Jenness}, Tim and {Jones}, Craig K. and {Joseph}, Prajwel and {Kalmbach}, J. Bryce and {Karamehmetoglu}, Emir and {Ka{\l}uszy{\'n}ski}, Miko{\l}aj and {Kelley}, Michael S.~P. and {Kern}, Nicholas and {Kerzendorf}, Wolfgang E. and {Koch}, Eric W. and {Kulumani}, Shankar and {Lee}, Antony and {Ly}, Chun and {Ma}, Zhiyuan and {MacBride}, Conor and {Maljaars}, Jakob M. and {Muna}, Demitri and {Murphy}, N.~A. and {Norman}, Henrik and {O'Steen}, Richard and {Oman}, Kyle A. and {Pacifici}, Camilla and {Pascual}, Sergio and {Pascual-Granado}, J. and {Patil}, Rohit R. and {Perren}, Gabriel I. and {Pickering}, Timothy E. and {Rastogi}, Tanuj and {Roulston}, Benjamin R. and {Ryan}, Daniel F. and {Rykoff}, Eli S. and {Sabater}, Jose and {Sakurikar}, Parikshit and {Salgado}, Jes{\'u}s and {Sanghi}, Aniket and {Saunders}, Nicholas and {Savchenko}, Volodymyr and {Schwardt}, Ludwig and {Seifert-Eckert}, Michael and {Shih}, Albert Y. and {Jain}, Anany Shrey and {Shukla}, Gyanendra and {Sick}, Jonathan and {Simpson}, Chris and {Singanamalla}, Sudheesh and {Singer}, Leo P. and {Singhal}, Jaladh and {Sinha}, Manodeep and {Sip{\H{o}}cz}, Brigitta M. and {Spitler}, Lee R. and {Stansby}, David and {Streicher}, Ole and {{\v{S}}umak}, Jani and {Swinbank}, John D. and {Taranu}, Dan S. and {Tewary}, Nikita and {Tremblay}, Grant R. and {de Val-Borro}, Miguel and {Van Kooten}, Samuel J. and {Vasovi{\'c}}, Zlatan and {Verma}, Shresth and {de Miranda Cardoso}, Jos{\'e} Vin{\'\i}cius and {Williams}, Peter K.~G. and {Wilson}, Tom J. and {Winkel}, Benjamin and {Wood-Vasey}, W.~M. and {Xue}, Rui and {Yoachim}, Peter and {Zhang}, Chen and {Zonca}, Andrea and {Astropy Project Contributors}},
        title = "{The Astropy Project: Sustaining and Growing a Community-oriented Open-source Project and the Latest Major Release (v5.0) of the Core Package}",
      journal = {\apj},
         year = 2022,
        month = aug,
       volume = {935},
       number = {2},
          eid = {167},
        pages = {167},
          doi = {10.3847/1538-4357/ac7c74},
archivePrefix = {arXiv},
       eprint = {2206.14220},
 primaryClass = {astro-ph.IM},
       adsurl = {https://ui.adsabs.harvard.edu/abs/2022ApJ...935..167A}
}

@ARTICLE{masuda2026kepler,
       author = {{Masuda}, Kento and {Dong}, Subo},
        title = "{Revisiting the Photometric Modulation Amplitudes of Kepler Planet Hosts: A Confounder-adjusted Test of Stellar Spin-Orbit Alignment}",
      journal = {\aj},
         year = 2026,
        month = dec,
       volume = {172},
       number = {6},
          eid = {322},
        pages = {322},
          doi = {10.3847/1538-3881/aeb92a},
archivePrefix = {arXiv},
       eprint = {2610.36664},
 primaryClass = {astro-ph.EP},
       adsurl = {https://scixplorer.org/abs/2026AJ....172..322M}
}

@ARTICLE{2004ApJ...602L.121M,
       author = {{Mathieu}, Robert D. and {Meibom}, S{\o}ren and {Dolan}, Christopher J.},
        title = "{WIYN Open Cluster Study. XVIII. The Tidal Circularization Cutoff Period of the Old Open Cluster NGC 188}",
      journal = {\apjl},
         year = 2004,
        month = feb,
       volume = {602},
       number = {2},
        pages = {L121-L123},
          doi = {10.1086/382686},
archivePrefix = {arXiv},
       eprint = {astro-ph/0401582},
 primaryClass = {astro-ph},
       adsurl = {https://scixplorer.org/abs/2004ApJ...602L.121M}
}

@ARTICLE{2019AJ....157...64L,
   author = {Rodrigo Luger and Eric Agol and Daniel Foreman-Mackey and David P. Fleming and Jacob Lustig-Yaeger and Russell Deitrick},
    title = "{{starry}: Analytic Occultation Light Curves}",
  journal = {\aj},
     year = 2019,
   volume = {157},
    pages = {64},
      doi = {10.3847/1538-3881/aae8e5}
}
\bibliographystyle{aasjournalv7}

\end{document}